\documentclass[twocolumn,floatfix,prd,nofootinbib,superscriptaddress]{revtex4-2}
\usepackage{color}
\usepackage{amsmath}
\usepackage{graphicx}
\usepackage{booktabs}
\usepackage{bm}
\newcommand\apjl{ApJL}
\newcommand\cqg{CQG}

\newcommand{\llmfig}{ Generated with LLM assistance per Appendix~\ref{app:llm}.}
\newcommand\cs{c_s}
\newcommand\nsat{n_{\rm sat}}

\newcommand\Msun{M_\odot}
\providecommand\result[1]{\ifcsname #1\endcsname\csname #1\endcsname\else\textbf{??#1??}\fi}

\expandafter\providecommand\csname AlignSoftNullFrac\endcsname{}\expandafter\renewcommand\csname AlignSoftNullFrac\endcsname{\ensuremath{8}}
\expandafter\providecommand\csname AlignSoftNullMedian\endcsname{}\expandafter\renewcommand\csname AlignSoftNullMedian\endcsname{\ensuremath{0.26}}
\expandafter\providecommand\csname AnchorMuL\endcsname{}\expandafter\renewcommand\csname AnchorMuL\endcsname{\ensuremath{1039}}
\expandafter\providecommand\csname BoundaryHighRatioLargeC\endcsname{}\expandafter\renewcommand\csname BoundaryHighRatioLargeC\endcsname{\ensuremath{0.67}}
\expandafter\providecommand\csname BoundaryLayerRatio\endcsname{}\expandafter\renewcommand\csname BoundaryLayerRatio\endcsname{\ensuremath{1.9}}
\expandafter\providecommand\csname BoundaryLowRatioProd\endcsname{}\expandafter\renewcommand\csname BoundaryLowRatioProd\endcsname{\ensuremath{1.5}}
\expandafter\providecommand\csname BoundaryRetainedProd\endcsname{}\expandafter\renewcommand\csname BoundaryRetainedProd\endcsname{\ensuremath{88}}
\expandafter\providecommand\csname BridgeSpanX\endcsname{}\expandafter\renewcommand\csname BridgeSpanX\endcsname{\ensuremath{3.0}}
\expandafter\providecommand\csname CmpBridgeNeffWin\endcsname{}\expandafter\renewcommand\csname CmpBridgeNeffWin\endcsname{\ensuremath{2.2}}
\expandafter\providecommand\csname CmpBridgePcs\endcsname{}\expandafter\renewcommand\csname CmpBridgePcs\endcsname{\ensuremath{8}}
\expandafter\providecommand\csname CmpBridgePcsWin\endcsname{}\expandafter\renewcommand\csname CmpBridgePcsWin\endcsname{\ensuremath{7.5}}
\expandafter\providecommand\csname CmpBridgeReach\endcsname{}\expandafter\renewcommand\csname CmpBridgeReach\endcsname{\ensuremath{87}}
\expandafter\providecommand\csname CmpBridgeRmed\endcsname{}\expandafter\renewcommand\csname CmpBridgeRmed\endcsname{\ensuremath{11.9}}
\expandafter\providecommand\csname CmpBridgeRsd\endcsname{}\expandafter\renewcommand\csname CmpBridgeRsd\endcsname{\ensuremath{1.4}}
\expandafter\providecommand\csname CmpBridgeSoftPct\endcsname{}\expandafter\renewcommand\csname CmpBridgeSoftPct\endcsname{\ensuremath{13}}
\expandafter\providecommand\csname CmpFinchN\endcsname{}\expandafter\renewcommand\csname CmpFinchN\endcsname{\ensuremath{53,911}}
\expandafter\providecommand\csname CmpFinchNeffWin\endcsname{}\expandafter\renewcommand\csname CmpFinchNeffWin\endcsname{\ensuremath{5.8}}
\expandafter\providecommand\csname CmpFinchPcs\endcsname{}\expandafter\renewcommand\csname CmpFinchPcs\endcsname{\ensuremath{22}}
\expandafter\providecommand\csname CmpFinchPcsWin\endcsname{}\expandafter\renewcommand\csname CmpFinchPcsWin\endcsname{\ensuremath{18}}
\expandafter\providecommand\csname CmpFinchReach\endcsname{}\expandafter\renewcommand\csname CmpFinchReach\endcsname{\ensuremath{99.9}}
\expandafter\providecommand\csname CmpFinchRmed\endcsname{}\expandafter\renewcommand\csname CmpFinchRmed\endcsname{\ensuremath{12.3}}
\expandafter\providecommand\csname CmpFinchRsd\endcsname{}\expandafter\renewcommand\csname CmpFinchRsd\endcsname{\ensuremath{2.7}}
\expandafter\providecommand\csname CmpFinchSoftPct\endcsname{}\expandafter\renewcommand\csname CmpFinchSoftPct\endcsname{\ensuremath{0.1}}
\expandafter\providecommand\csname CmpFinchSub\endcsname{}\expandafter\renewcommand\csname CmpFinchSub\endcsname{\ensuremath{4,000}}
\expandafter\providecommand\csname CmpLcehlArgmaxWin\endcsname{}\expandafter\renewcommand\csname CmpLcehlArgmaxWin\endcsname{\ensuremath{73}}
\expandafter\providecommand\csname CmpLcehlN\endcsname{}\expandafter\renewcommand\csname CmpLcehlN\endcsname{\ensuremath{319,998}}
\expandafter\providecommand\csname CmpLcehlPcs\endcsname{}\expandafter\renewcommand\csname CmpLcehlPcs\endcsname{\ensuremath{20}}
\expandafter\providecommand\csname CmpLcehlPcsWinLower\endcsname{}\expandafter\renewcommand\csname CmpLcehlPcsWinLower\endcsname{\ensuremath{13}}
\expandafter\providecommand\csname CmpLcehlReach\endcsname{}\expandafter\renewcommand\csname CmpLcehlReach\endcsname{\ensuremath{53}}
\expandafter\providecommand\csname CmpLcehlRmed\endcsname{}\expandafter\renewcommand\csname CmpLcehlRmed\endcsname{\ensuremath{11.9}}
\expandafter\providecommand\csname CmpLcehlRsd\endcsname{}\expandafter\renewcommand\csname CmpLcehlRsd\endcsname{\ensuremath{2.3}}
\expandafter\providecommand\csname CmpLcehlSoftPct\endcsname{}\expandafter\renewcommand\csname CmpLcehlSoftPct\endcsname{\ensuremath{47}}
\expandafter\providecommand\csname DriftBiasProd\endcsname{}\expandafter\renewcommand\csname DriftBiasProd\endcsname{\ensuremath{0.7}}
\expandafter\providecommand\csname DriftCutMmaxShiftSd\endcsname{}\expandafter\renewcommand\csname DriftCutMmaxShiftSd\endcsname{\ensuremath{0.03}}
\expandafter\providecommand\csname DriftLevelsRelspread\endcsname{}\expandafter\renewcommand\csname DriftLevelsRelspread\endcsname{\ensuremath{217}}
\expandafter\providecommand\csname DriftSdLargeC\endcsname{}\expandafter\renewcommand\csname DriftSdLargeC\endcsname{\ensuremath{8.3}}
\expandafter\providecommand\csname DriftSdProdHi\endcsname{}\expandafter\renewcommand\csname DriftSdProdHi\endcsname{\ensuremath{3.7}}
\expandafter\providecommand\csname DriftSdProdLo\endcsname{}\expandafter\renewcommand\csname DriftSdProdLo\endcsname{\ensuremath{1.2}}
\expandafter\providecommand\csname DriftSdSmallC\endcsname{}\expandafter\renewcommand\csname DriftSdSmallC\endcsname{\ensuremath{0.1}}
\expandafter\providecommand\csname FEightLamFivePctRatio\endcsname{}\expandafter\renewcommand\csname FEightLamFivePctRatio\endcsname{\ensuremath{3.6}}
\expandafter\providecommand\csname FEightRFivePctShiftSd\endcsname{}\expandafter\renewcommand\csname FEightRFivePctShiftSd\endcsname{\ensuremath{1.1}}
\expandafter\providecommand\csname FEightRLargeC\endcsname{}\expandafter\renewcommand\csname FEightRLargeC\endcsname{\ensuremath{12.1}}
\expandafter\providecommand\csname FEightRSmallC\endcsname{}\expandafter\renewcommand\csname FEightRSmallC\endcsname{\ensuremath{11.9}}
\expandafter\providecommand\csname FEightRsdShrinkPct\endcsname{}\expandafter\renewcommand\csname FEightRsdShrinkPct\endcsname{\ensuremath{34}}
\expandafter\providecommand\csname FEightShiftLamSd\endcsname{}\expandafter\renewcommand\csname FEightShiftLamSd\endcsname{\ensuremath{0.02}}
\expandafter\providecommand\csname FEightShiftMmaxSd\endcsname{}\expandafter\renewcommand\csname FEightShiftMmaxSd\endcsname{\ensuremath{0.21}}
\expandafter\providecommand\csname FEightShiftRSd\endcsname{}\expandafter\renewcommand\csname FEightShiftRSd\endcsname{\ensuremath{0.11}}
\expandafter\providecommand\csname GkksCodeDriftMed\endcsname{}\expandafter\renewcommand\csname GkksCodeDriftMed\endcsname{\ensuremath{-2.7}}
\expandafter\providecommand\csname GkksCodeDriftSd\endcsname{}\expandafter\renewcommand\csname GkksCodeDriftSd\endcsname{\ensuremath{1.0}}
\expandafter\providecommand\csname GkksCodeMaxCs\endcsname{}\expandafter\renewcommand\csname GkksCodeMaxCs\endcsname{\ensuremath{1.5}}
\expandafter\providecommand\csname GkksCodeN\endcsname{}\expandafter\renewcommand\csname GkksCodeN\endcsname{\ensuremath{300}}
\expandafter\providecommand\csname GkksCodeViolPct\endcsname{}\expandafter\renewcommand\csname GkksCodeViolPct\endcsname{\ensuremath{23}}
\expandafter\providecommand\csname GkksConvHi\endcsname{}\expandafter\renewcommand\csname GkksConvHi\endcsname{\ensuremath{29}}
\expandafter\providecommand\csname GkksConvLo\endcsname{}\expandafter\renewcommand\csname GkksConvLo\endcsname{\ensuremath{22}}
\expandafter\providecommand\csname GkksConvMax\endcsname{}\expandafter\renewcommand\csname GkksConvMax\endcsname{\ensuremath{1.4}}
\expandafter\providecommand\csname GkksDriftSdHi\endcsname{}\expandafter\renewcommand\csname GkksDriftSdHi\endcsname{\ensuremath{2.8}}
\expandafter\providecommand\csname GkksDriftSdLo\endcsname{}\expandafter\renewcommand\csname GkksDriftSdLo\endcsname{\ensuremath{1.1}}
\expandafter\providecommand\csname GkksMaxCs\endcsname{}\expandafter\renewcommand\csname GkksMaxCs\endcsname{\ensuremath{1.5}}
\expandafter\providecommand\csname GkksViolTypical\endcsname{}\expandafter\renewcommand\csname GkksViolTypical\endcsname{\ensuremath{23}}
\expandafter\providecommand\csname IntPMaxCThree\endcsname{}\expandafter\renewcommand\csname IntPMaxCThree\endcsname{\ensuremath{0.01}}
\expandafter\providecommand\csname IntPMaxCTwo\endcsname{}\expandafter\renewcommand\csname IntPMaxCTwo\endcsname{\ensuremath{0.10}}
\expandafter\providecommand\csname KMFracAbove\endcsname{}\expandafter\renewcommand\csname KMFracAbove\endcsname{\ensuremath{8}}
\expandafter\providecommand\csname KMFracAboveTov\endcsname{}\expandafter\renewcommand\csname KMFracAboveTov\endcsname{\ensuremath{5.6}}
\expandafter\providecommand\csname KMMarginMed\endcsname{}\expandafter\renewcommand\csname KMMarginMed\endcsname{\ensuremath{0.47}}
\expandafter\providecommand\csname KMMarginMedTov\endcsname{}\expandafter\renewcommand\csname KMMarginMedTov\endcsname{\ensuremath{0.47}}
\expandafter\providecommand\csname KMNAboveTov\endcsname{}\expandafter\renewcommand\csname KMNAboveTov\endcsname{\ensuremath{27}}
\expandafter\providecommand\csname KMReachTwoTov\endcsname{}\expandafter\renewcommand\csname KMReachTwoTov\endcsname{\ensuremath{478}}
\expandafter\providecommand\csname KMWorstTov\endcsname{}\expandafter\renewcommand\csname KMWorstTov\endcsname{\ensuremath{280}}
\expandafter\providecommand\csname LdAllFracGtOneTen\endcsname{}\expandafter\renewcommand\csname LdAllFracGtOneTen\endcsname{\ensuremath{9}}
\expandafter\providecommand\csname LdBandBridgeHalf\endcsname{}\expandafter\renewcommand\csname LdBandBridgeHalf\endcsname{\ensuremath{2.2}}
\expandafter\providecommand\csname LdBandBridgeOne\endcsname{}\expandafter\renewcommand\csname LdBandBridgeOne\endcsname{\ensuremath{0.55}}
\expandafter\providecommand\csname LdBandBridgeTwo\endcsname{}\expandafter\renewcommand\csname LdBandBridgeTwo\endcsname{\ensuremath{0.55}}
\expandafter\providecommand\csname LdBandFinchOne\endcsname{}\expandafter\renewcommand\csname LdBandFinchOne\endcsname{\ensuremath{1.5}}
\expandafter\providecommand\csname LdBandFinchTwo\endcsname{}\expandafter\renewcommand\csname LdBandFinchTwo\endcsname{\ensuremath{1.4}}
\expandafter\providecommand\csname LdBandLcehlOne\endcsname{}\expandafter\renewcommand\csname LdBandLcehlOne\endcsname{\ensuremath{1.6}}
\expandafter\providecommand\csname LdBandLcehlTwo\endcsname{}\expandafter\renewcommand\csname LdBandLcehlTwo\endcsname{\ensuremath{2.2}}
\expandafter\providecommand\csname LdHandoverFour\endcsname{}\expandafter\renewcommand\csname LdHandoverFour\endcsname{\ensuremath{0.06}}
\expandafter\providecommand\csname LdHandoverSat\endcsname{}\expandafter\renewcommand\csname LdHandoverSat\endcsname{\ensuremath{0.99}}
\expandafter\providecommand\csname LdLsymAllMed\endcsname{}\expandafter\renewcommand\csname LdLsymAllMed\endcsname{\ensuremath{67}}
\expandafter\providecommand\csname LdLsymAtMax\endcsname{}\expandafter\renewcommand\csname LdLsymAtMax\endcsname{\ensuremath{120}}
\expandafter\providecommand\csname LdLsymCap\endcsname{}\expandafter\renewcommand\csname LdLsymCap\endcsname{\ensuremath{120}}
\expandafter\providecommand\csname LdLsymTopMed\endcsname{}\expandafter\renewcommand\csname LdLsymTopMed\endcsname{\ensuremath{117}}
\expandafter\providecommand\csname LdMatchBridgeMed\endcsname{}\expandafter\renewcommand\csname LdMatchBridgeMed\endcsname{\ensuremath{11.9}}
\expandafter\providecommand\csname LdMatchBridgeSd\endcsname{}\expandafter\renewcommand\csname LdMatchBridgeSd\endcsname{\ensuremath{1.4}}
\expandafter\providecommand\csname LdMatchFinchFrac\endcsname{}\expandafter\renewcommand\csname LdMatchFinchFrac\endcsname{\ensuremath{46}}
\expandafter\providecommand\csname LdMatchFinchMed\endcsname{}\expandafter\renewcommand\csname LdMatchFinchMed\endcsname{\ensuremath{11.9}}
\expandafter\providecommand\csname LdMatchFinchSd\endcsname{}\expandafter\renewcommand\csname LdMatchFinchSd\endcsname{\ensuremath{1.9}}
\expandafter\providecommand\csname LdMatchLcehlFrac\endcsname{}\expandafter\renewcommand\csname LdMatchLcehlFrac\endcsname{\ensuremath{34}}
\expandafter\providecommand\csname LdMatchLcehlMed\endcsname{}\expandafter\renewcommand\csname LdMatchLcehlMed\endcsname{\ensuremath{12.2}}
\expandafter\providecommand\csname LdMatchLcehlSd\endcsname{}\expandafter\renewcommand\csname LdMatchLcehlSd\endcsname{\ensuremath{1.5}}
\expandafter\providecommand\csname LdPtwoMedBridge\endcsname{}\expandafter\renewcommand\csname LdPtwoMedBridge\endcsname{\ensuremath{24}}
\expandafter\providecommand\csname LdPtwoMedFinch\endcsname{}\expandafter\renewcommand\csname LdPtwoMedFinch\endcsname{\ensuremath{26}}
\expandafter\providecommand\csname LdPtwoMedLcehl\endcsname{}\expandafter\renewcommand\csname LdPtwoMedLcehl\endcsname{\ensuremath{7.6}}
\expandafter\providecommand\csname LdRmaxBridge\endcsname{}\expandafter\renewcommand\csname LdRmaxBridge\endcsname{\ensuremath{14.2}}
\expandafter\providecommand\csname LdRmaxFinch\endcsname{}\expandafter\renewcommand\csname LdRmaxFinch\endcsname{\ensuremath{23.2}}
\expandafter\providecommand\csname LdRmaxLcehl\endcsname{}\expandafter\renewcommand\csname LdRmaxLcehl\endcsname{\ensuremath{20.3}}
\expandafter\providecommand\csname LdSpearRP\endcsname{}\expandafter\renewcommand\csname LdSpearRP\endcsname{\ensuremath{0.80}}
\expandafter\providecommand\csname LdTopFracGtOneTen\endcsname{}\expandafter\renewcommand\csname LdTopFracGtOneTen\endcsname{\ensuremath{100}}
\expandafter\providecommand\csname LevCosFracAligned\endcsname{}\expandafter\renewcommand\csname LevCosFracAligned\endcsname{\ensuremath{23}}
\expandafter\providecommand\csname LevCosMax\endcsname{}\expandafter\renewcommand\csname LevCosMax\endcsname{\ensuremath{0.99}}
\expandafter\providecommand\csname LevCosMedian\endcsname{}\expandafter\renewcommand\csname LevCosMedian\endcsname{\ensuremath{0.42}}
\expandafter\providecommand\csname LevCosNullMedian\endcsname{}\expandafter\renewcommand\csname LevCosNullMedian\endcsname{\ensuremath{0.24}}
\expandafter\providecommand\csname LevDroppedMax\endcsname{}\expandafter\renewcommand\csname LevDroppedMax\endcsname{\ensuremath{14}}
\expandafter\providecommand\csname LevDroppedMin\endcsname{}\expandafter\renewcommand\csname LevDroppedMin\endcsname{\ensuremath{3}}
\expandafter\providecommand\csname LevHZeroHi\endcsname{}\expandafter\renewcommand\csname LevHZeroHi\endcsname{\ensuremath{2}}
\expandafter\providecommand\csname LevHZeroLo\endcsname{}\expandafter\renewcommand\csname LevHZeroLo\endcsname{\ensuremath{1}}
\expandafter\providecommand\csname LevMaxH\endcsname{}\expandafter\renewcommand\csname LevMaxH\endcsname{\ensuremath{1.0000}}
\expandafter\providecommand\csname LevNEnsembles\endcsname{}\expandafter\renewcommand\csname LevNEnsembles\endcsname{\ensuremath{4}}
\expandafter\providecommand\csname LevPopFracSoft\endcsname{}\expandafter\renewcommand\csname LevPopFracSoft\endcsname{\ensuremath{12}}
\expandafter\providecommand\csname LevPopMmaxMed\endcsname{}\expandafter\renewcommand\csname LevPopMmaxMed\endcsname{\ensuremath{2.01}}
\expandafter\providecommand\csname LevScreenedFracSoft\endcsname{}\expandafter\renewcommand\csname LevScreenedFracSoft\endcsname{\ensuremath{77}}
\expandafter\providecommand\csname LevScreenedMmaxMed\endcsname{}\expandafter\renewcommand\csname LevScreenedMmaxMed\endcsname{\ensuremath{1.24}}
\expandafter\providecommand\csname LevScreenedN\endcsname{}\expandafter\renewcommand\csname LevScreenedN\endcsname{\ensuremath{31}}
\expandafter\providecommand\csname MedianMinCsLargeC\endcsname{}\expandafter\renewcommand\csname MedianMinCsLargeC\endcsname{\ensuremath{0.17}}
\expandafter\providecommand\csname NeffLargeC\endcsname{}\expandafter\renewcommand\csname NeffLargeC\endcsname{\ensuremath{1.5}}
\expandafter\providecommand\csname NeffProdHi\endcsname{}\expandafter\renewcommand\csname NeffProdHi\endcsname{\ensuremath{2.3}}
\expandafter\providecommand\csname NeffProdLo\endcsname{}\expandafter\renewcommand\csname NeffProdLo\endcsname{\ensuremath{3.8}}
\expandafter\providecommand\csname NeffProdMix\endcsname{}\expandafter\renewcommand\csname NeffProdMix\endcsname{\ensuremath{3.1}}
\expandafter\providecommand\csname NeffSmallC\endcsname{}\expandafter\renewcommand\csname NeffSmallC\endcsname{\ensuremath{8.2}}
\expandafter\providecommand\csname NepDecorrN\endcsname{}\expandafter\renewcommand\csname NepDecorrN\endcsname{\ensuremath{845}}
\expandafter\providecommand\csname ObsMmaxMed\endcsname{}\expandafter\renewcommand\csname ObsMmaxMed\endcsname{\ensuremath{2.0}}
\expandafter\providecommand\csname ObsNReachFourteen\endcsname{}\expandafter\renewcommand\csname ObsNReachFourteen\endcsname{\ensuremath{845}}
\expandafter\providecommand\csname ObsNReachTwo\endcsname{}\expandafter\renewcommand\csname ObsNReachTwo\endcsname{\ensuremath{473}}
\expandafter\providecommand\csname ObsNTotal\endcsname{}\expandafter\renewcommand\csname ObsNTotal\endcsname{\ensuremath{972}}
\expandafter\providecommand\csname ObsRFourteenMed\endcsname{}\expandafter\renewcommand\csname ObsRFourteenMed\endcsname{\ensuremath{11.9}}
\expandafter\providecommand\csname PMaxLargeC\endcsname{}\expandafter\renewcommand\csname PMaxLargeC\endcsname{\ensuremath{0.000}}
\expandafter\providecommand\csname PMaxProdHi\endcsname{}\expandafter\renewcommand\csname PMaxProdHi\endcsname{\ensuremath{0.020}}
\expandafter\providecommand\csname PMaxProdLo\endcsname{}\expandafter\renewcommand\csname PMaxProdLo\endcsname{\ensuremath{0.19}}
\expandafter\providecommand\csname PMaxSmallC\endcsname{}\expandafter\renewcommand\csname PMaxSmallC\endcsname{\ensuremath{0.89}}
\expandafter\providecommand\csname PercDriftCutMmaxShiftSd\endcsname{}\expandafter\renewcommand\csname PercDriftCutMmaxShiftSd\endcsname{\ensuremath{0.05}}
\expandafter\providecommand\csname PostcutN\endcsname{}\expandafter\renewcommand\csname PostcutN\endcsname{\ensuremath{478}}
\expandafter\providecommand\csname PostcutPartAll\endcsname{}\expandafter\renewcommand\csname PostcutPartAll\endcsname{\ensuremath{1.61}}
\expandafter\providecommand\csname PostcutPartCut\endcsname{}\expandafter\renewcommand\csname PostcutPartCut\endcsname{\ensuremath{1.11}}
\expandafter\providecommand\csname PostcutPartStdAll\endcsname{}\expandafter\renewcommand\csname PostcutPartStdAll\endcsname{\ensuremath{10.9}}
\expandafter\providecommand\csname PostcutPartStdCut\endcsname{}\expandafter\renewcommand\csname PostcutPartStdCut\endcsname{\ensuremath{6.6}}
\expandafter\providecommand\csname PostcutScreened\endcsname{}\expandafter\renewcommand\csname PostcutScreened\endcsname{\ensuremath{4}}
\expandafter\providecommand\csname PriorOddsSubcausal\endcsname{}\expandafter\renewcommand\csname PriorOddsSubcausal\endcsname{\ensuremath{49}}
\expandafter\providecommand\csname PriorOddsSubcausalProd\endcsname{}\expandafter\renewcommand\csname PriorOddsSubcausalProd\endcsname{\ensuremath{12}}
\expandafter\providecommand\csname ProdBridgeCsEnsMax\endcsname{}\expandafter\renewcommand\csname ProdBridgeCsEnsMax\endcsname{\ensuremath{1.0000}}
\expandafter\providecommand\csname ProdBridgeCsMaxFrac\endcsname{}\expandafter\renewcommand\csname ProdBridgeCsMaxFrac\endcsname{\ensuremath{7.3}}
\expandafter\providecommand\csname ReinjDriftRatioHi\endcsname{}\expandafter\renewcommand\csname ReinjDriftRatioHi\endcsname{\ensuremath{1.7}}
\expandafter\providecommand\csname ReinjDriftRatioLo\endcsname{}\expandafter\renewcommand\csname ReinjDriftRatioLo\endcsname{\ensuremath{1.5}}
\expandafter\providecommand\csname ReinjFailCsMed\endcsname{}\expandafter\renewcommand\csname ReinjFailCsMed\endcsname{\ensuremath{0.90}}
\expandafter\providecommand\csname ReinjFailEdgeFrac\endcsname{}\expandafter\renewcommand\csname ReinjFailEdgeFrac\endcsname{\ensuremath{33}}
\expandafter\providecommand\csname ReinjFailPct\endcsname{}\expandafter\renewcommand\csname ReinjFailPct\endcsname{\ensuremath{11.8}}
\expandafter\providecommand\csname ReinjFailProdHi\endcsname{}\expandafter\renewcommand\csname ReinjFailProdHi\endcsname{\ensuremath{3}}
\expandafter\providecommand\csname ReinjFailProdLo\endcsname{}\expandafter\renewcommand\csname ReinjFailProdLo\endcsname{\ensuremath{13}}
\expandafter\providecommand\csname ReinjOkPct\endcsname{}\expandafter\renewcommand\csname ReinjOkPct\endcsname{\ensuremath{88}}
\expandafter\providecommand\csname ReinjPassCsMed\endcsname{}\expandafter\renewcommand\csname ReinjPassCsMed\endcsname{\ensuremath{0.82}}
\expandafter\providecommand\csname ReinjPassEdgeFrac\endcsname{}\expandafter\renewcommand\csname ReinjPassEdgeFrac\endcsname{\ensuremath{16}}
\expandafter\providecommand\csname RepOthersReconPct\endcsname{}\expandafter\renewcommand\csname RepOthersReconPct\endcsname{\ensuremath{0.3}}
\expandafter\providecommand\csname RepTwelveReconPct\endcsname{}\expandafter\renewcommand\csname RepTwelveReconPct\endcsname{\ensuremath{8}}
\expandafter\providecommand\csname ScanCells\endcsname{}\expandafter\renewcommand\csname ScanCells\endcsname{\ensuremath{28}}
\expandafter\providecommand\csname ScanDrawsTotal\endcsname{}\expandafter\renewcommand\csname ScanDrawsTotal\endcsname{\ensuremath{14000}}
\expandafter\providecommand\csname ScanPerCell\endcsname{}\expandafter\renewcommand\csname ScanPerCell\endcsname{\ensuremath{500}}
\expandafter\providecommand\csname SpearDriftMmax\endcsname{}\expandafter\renewcommand\csname SpearDriftMmax\endcsname{\ensuremath{-0.32}}
\expandafter\providecommand\csname SpearKsymLam\endcsname{}\expandafter\renewcommand\csname SpearKsymLam\endcsname{\ensuremath{-0.06}}
\expandafter\providecommand\csname SpearKsymPtwo\endcsname{}\expandafter\renewcommand\csname SpearKsymPtwo\endcsname{\ensuremath{0.72}}
\expandafter\providecommand\csname SpearLsymLam\endcsname{}\expandafter\renewcommand\csname SpearLsymLam\endcsname{\ensuremath{0.51}}
\expandafter\providecommand\csname SpearNepMmaxMax\endcsname{}\expandafter\renewcommand\csname SpearNepMmaxMax\endcsname{\ensuremath{0.09}}
\expandafter\providecommand\csname SpecDevProdLo\endcsname{}\expandafter\renewcommand\csname SpecDevProdLo\endcsname{\ensuremath{15}}
\expandafter\providecommand\csname SpecModesProdHi\endcsname{}\expandafter\renewcommand\csname SpecModesProdHi\endcsname{\ensuremath{2}}
\expandafter\providecommand\csname SpecModesProdLo\endcsname{}\expandafter\renewcommand\csname SpecModesProdLo\endcsname{\ensuremath{4}}
\expandafter\providecommand\csname SpecModesSmallC\endcsname{}\expandafter\renewcommand\csname SpecModesSmallC\endcsname{\ensuremath{19}}
\expandafter\providecommand\csname SpecRatioProdHi\endcsname{}\expandafter\renewcommand\csname SpecRatioProdHi\endcsname{\ensuremath{1.16}}
\expandafter\providecommand\csname SpecRatioProdLo\endcsname{}\expandafter\renewcommand\csname SpecRatioProdLo\endcsname{\ensuremath{1.10}}
\expandafter\providecommand\csname SpecRatioSmallC\endcsname{}\expandafter\renewcommand\csname SpecRatioSmallC\endcsname{\ensuremath{0.99}}
\expandafter\providecommand\csname TaperDriftSd\endcsname{}\expandafter\renewcommand\csname TaperDriftSd\endcsname{\ensuremath{0.01}}
\expandafter\providecommand\csname TaperMaxCs\endcsname{}\expandafter\renewcommand\csname TaperMaxCs\endcsname{\ensuremath{10.1}}
\expandafter\providecommand\csname TaperMaxSmallW\endcsname{}\expandafter\renewcommand\csname TaperMaxSmallW\endcsname{\ensuremath{20}}
\expandafter\providecommand\csname TaperMaxWideW\endcsname{}\expandafter\renewcommand\csname TaperMaxWideW\endcsname{\ensuremath{1.5}}
\expandafter\providecommand\csname TaperViolHi\endcsname{}\expandafter\renewcommand\csname TaperViolHi\endcsname{\ensuremath{90}}
\expandafter\providecommand\csname TaperViolLo\endcsname{}\expandafter\renewcommand\csname TaperViolLo\endcsname{\ensuremath{69}}
\expandafter\providecommand\csname TaperWidthViolHi\endcsname{}\expandafter\renewcommand\csname TaperWidthViolHi\endcsname{\ensuremath{97}}
\expandafter\providecommand\csname TaperWidthViolLo\endcsname{}\expandafter\renewcommand\csname TaperWidthViolLo\endcsname{\ensuremath{70}}

\expandafter\providecommand\csname FeaturePairs\endcsname{4,096}
\expandafter\providecommand\csname FeaturePriorC02\endcsname{26}
\expandafter\providecommand\csname FeaturePostC02\endcsname{9.4}
\expandafter\providecommand\csname FeatureTotalEssC02\endcsname{1723}
\expandafter\providecommand\csname FeatureClassEssC02\endcsname{193}
\expandafter\providecommand\csname FeaturePriorC04\endcsname{6}
\expandafter\providecommand\csname FeaturePostC04\endcsname{2.5}
\expandafter\providecommand\csname FeatureTotalEssC04\endcsname{1743}
\expandafter\providecommand\csname FeatureClassEssC04\endcsname{56}
\expandafter\providecommand\csname FeatureRadiusLowerShift\endcsname{0.4}
\expandafter\providecommand\csname FeatureDeltaLo\endcsname{6}
\expandafter\providecommand\csname FeatureDeltaHi\endcsname{8}
\expandafter\providecommand\csname FeatureRefinedPairs\endcsname{256}
\expandafter\providecommand\csname FeatureCentralGridPp\endcsname{0.27}
\expandafter\providecommand\csname FeatureEosGridPp\endcsname{0.02}
\expandafter\providecommand\csname FeatureProminenceBound\endcsname{\ensuremath{2\times10^{-6}}}
\expandafter\providecommand\csname FeatureReferenceTolerance\endcsname{\ensuremath{3\times10^{-5}}}

\expandafter\providecommand\csname MetricDensityC02\endcsname{7}
\expandafter\providecommand\csname MetricBridgeC02\endcsname{17}
\expandafter\providecommand\csname MetricBridgeLooseC02\endcsname{14}
\expandafter\providecommand\csname MetricDensityC04\endcsname{4}
\expandafter\providecommand\csname MetricBridgeC04\endcsname{9}
\expandafter\providecommand\csname MetricBridgeLooseC04\endcsname{7}
\expandafter\providecommand\csname MetricStellarN\endcsname{586}
\expandafter\providecommand\csname MetricStellarMin\endcsname{7}
\expandafter\providecommand\csname MetricStellarMax\endcsname{10}

\expandafter\providecommand\csname RadiusScanPairs\endcsname{2,048}
\expandafter\providecommand\csname RadiusScanSettings\endcsname{9}
\expandafter\providecommand\csname RadiusScanProductionShift\endcsname{0.4}
\expandafter\providecommand\csname RadiusScanRefinedPairs\endcsname{128}
\expandafter\providecommand\csname RadiusScanGridBound\endcsname{0.01}

\expandafter\providecommand\csname ResolutionModesAC02\endcsname{2}
\expandafter\providecommand\csname ResolutionModesBC02\endcsname{5}
\expandafter\providecommand\csname ResolutionModesCC02\endcsname{6}
\expandafter\providecommand\csname ResolutionModesAC04\endcsname{1}
\expandafter\providecommand\csname ResolutionModesBC04\endcsname{3}
\expandafter\providecommand\csname ResolutionModesCC04\endcsname{4}
\expandafter\providecommand\csname ResolutionSigmaNICER\endcsname{0.14}
\expandafter\providecommand\csname ResolutionSigmaB2\endcsname{0.007}
\expandafter\providecommand\csname ResolutionSigmaB3\endcsname{0.004}

\begin{document}

\title{Assessing the impact of smoothing priors on nonparametric inference
of the nuclear equation of state}
\author{R.~O'Shaughnessy}\affiliation{Rochester Institute of Technology}
\author{Z.~Zhu}\affiliation{Rochester Institute of Technology}

\begin{abstract}
Inferences of the dense-matter equation of state increasingly rely on
``nonparametric'' priors: ensembles of candidate pressure--density relations
generated from a functional and often stochastic prior.  A leading construction, the constrained
Gaussian-process bridge of Gorda et al., draws a jagged but thermodynamically
consistent curve between a nuclear anchor and a perturbative-QCD anchor, then
smooths it by diffusion.  Expanding upon an issue identified and acknowledged in the original study,
we clarify two key physical limitations. 
 First, the smoothing
strongly suppresses the sharp sound-speed features at the heart of the
quark-matter-core and phase-transition debates, at a rate set chiefly by a
hand-chosen smoothing length.  At the QCD junction density in particular, this construction introduces either thermodynamic
inconsistencies or, when mitigated, biases against systems with extremal sound speed.
Second, at fixed nuclear inputs, increasing the smoothing parameter $c$ from $0.2$ to $0.4$
reduces the effective sound speed dimension from five to three (defined
at $5\%$ relative
RMS reconstruction error).
At fixed nuclear inputs and using the same NICER and radio-pulsar information,
increasing the smoothing length from $c=0.2$ to $0.4$
raises the lower edge
of the central $90\%$ radius interval at $1.4\,\Msun$ by about $0.4\,$km.
\end{abstract}
\maketitle

\section{Introduction}
\label{sec:intro}

The equation of state (EOS) of cold, catalyzed matter above nuclear
saturation density connects gravitational-wave astronomy, X-ray timing,
radio pulsar timing, and nuclear theory. Binary neutron-star tidal
measurements \cite{GW170817,GW170817_EOS,GW190425}, NICER mass--radius
measurements \cite{Miller2019,Salmi2024,Dittmann2024,Choudhury2024,Mauviard2025,J0030_2026},
and massive pulsars \cite{Antoniadis2013,Fonseca2021,Saffer2025} constrain
stellar structure. Chiral effective field theory (EFT) constrains the
low-density EOS \cite{Drischler2019,Tews2018}, while perturbative QCD
(pQCD) constrains its high-density continuation
\cite{Gorda2021,KomoltsevKurkela2022,Gorda2023pQCD}. Between these density regimes,
inferences can remain sensitive to the assumed prior
\cite{LandryEssick2019,Legred2021,Ofengeim2026,Biswas2025extrap}.
The effect of pQCD also depends on how the EOS is continued from
stellar to perturbative densities \cite{KomoltsevEtAl2024PQCD,Finch2025}.

Because parametric EOS families build in unintended correlations
\cite{Legred2022Correlations,Carney2018,Essick2020}, the community has moved toward nonparametric
priors: ensembles of candidate EOS curves generated by Gaussian processes
or related stochastic rules \cite{LandryEssick2019,Legred2021,Finch2025,
Mroczek2023,Semposki2026,Ng2025,gwastro-pe-ns-McginnRapidNeutronStar2024,gwastro-mergers-ns-SunNewBayesianFramework2026}.
The constrained Gaussian-process bridge of Gorda, Komoltsev,
Kurkela \& Sunde \cite{GKKS2025bridge} (hereafter GKKS) provides functional prior which builds in mechanical stability,
causality, and thermodynamic consistency while matching desired low- and high-density limits. 
 The construction has two
stages: a generator that draws a jagged consistent curve filling the
allowed space, and a diffusion that smooths it, with a smoothing length
chosen by hand.   In our previous investigation \cite{PaperOneAdaptive}, we also adopt this prior,
with a slight reformulation of its smoothing step that guarantees causality.

Nonparametric methods have been presented both  to mitigate a known problem --  avoid implicit priors inherited inconsistently from different
functional representations -- and provide discovery potential.
For example, neutron stars may harbor quark-matter cores \cite{gwastro-mergers-ns-AnnalaEvidenceQuarkMatter2020,Annala2023Deconfined}; a nonparametric model should better
capture that feature.
Likewise, the sound speed may exceed the expected high-density ultrarelativistic (conformal) value  $\cs^2=1/3$
\cite{gwastro-mergers-ns-BedaqueSoundVelocityBound2015,Tews2018,Altiparmak2022}.
In both cases, the increased expressiveness and well-understood universally-interpretable functional prior of Gaussian
processes  suggests these methods provide an avenue to resolve these two questions \cite{Essick2020,Essick2023Transitions,Finch2025}.
In practice, however, as demonstrated in our previous study \cite{PaperOneAdaptive}, nonparametric priors often have
substantially less practial expressiveness than often expected: their observationally-effective dimension can be surprisingly low.
In this paper, we focus on a subtler issue: that the construction of these Gaussian process models can introduce subtle,
unanticipiated biases.
Specifically, we argue that the smoothing length removes the most interesting sharp features which motivate the use of
nonparametric methods for phase-transition discovery. We point out that the specific GKKS construction introduces a
selection bias against extreme sound speed. Finally, we demonstrate that the intrinsic model dimension (for sound speed
versus density) is low, due to the typical smoothing lengths adopted in practice.

Section~\ref{sec:construction} describes the bridge construction,
transition diagnostic, and effective-dimension measures.
Section~\ref{sec:edges} presents their dependence on smoothing and the
resulting changes in the score-weighted softening probability and
radius lower limit. Section~\ref{sec:discuss} discusses the implications.
Following the previous study, we use an effective dimension to characterize the complexity of the model space; for
context, Appendix \ref{app:participation} provides an alternative quantity which correlates with effective dimension and
reflects similar limitations of the model space.
Appendix~\ref{app:reinject} provides the boundary and pressure-matching tests,
Appendix~\ref{app:feature_test} the weighting and numerical checks,
and Appendix~\ref{app:observational_resolution} the observing-scale estimates.
Supplemental Material collects comparisons with published priors and
additional boundary and observable-space diagnostics.

\section{Methods}

\label{sec:construction}
\subsection{Constrained bridges and smoothing}

Below $2\nsat$, our EOS uses the empirical nuclear metamodel of
Ref.~\cite{Margueron2018}, with the four parameters in
Table~\ref{tab:model} sampled independently and uniformly. A single
polytrope extends the metamodel from its base density $n_{\rm min}$ to
the stellar surface. Above $2\nsat$, a constrained bridge joins the metamodel to a
pQCD matching point. The dimensionless parameter $X$ sets the pQCD
renormalization scale and changes the pressure and density of that
matching point \cite{KomoltsevKurkela2022}. The companion paper
\cite{PaperOneAdaptive} describes the numerical validation and
compressed stellar representation.

The nuclear-parameter ranges extend beyond the chiral-EFT band
\cite{Drischler2019}. Their finite extent affects the width and limits
of the radius distribution independently of bridge smoothing
(see the companion paper and Supplemental Material).

\begin{table}
\caption{\label{tab:model} The composite EOS prior. The nuclear parameters are
sampled independently and uniformly; the bridge smoothing length $c$
and recursion depth $\ell_{\rm f}$ are varied in Sec.~\ref{sec:edges}.}
\begin{ruledtabular}
\footnotesize
\begin{tabular}{lll}
density & model & sampled freedom \\
\hline
below $n_{\rm min}$ & polytropic tail & none (convention) \\
$n_{\rm min}$--$2\nsat$ & metamodel & $E_{\rm sym}\in[28,38]$ \\
 & & $L_{\rm sym}\in[20,120]$ \\
 & & $K_{\rm sym}\in[-300,100]$ \\
 & & $K_{\rm sat}\in[200,280]$ \\
above $2\nsat$ & bridge & $c\in[0.2,0.4]$, $\ell_{\rm f}$ \\
 & & $X\in[1,4]$ \\
\end{tabular}
\end{ruledtabular}
\centerline{\footnotesize All empirical parameters in MeV.}
\end{table}
The bridge is constructed in baryon chemical potential $\mu$ and
number density $n$. For cold, catalyzed matter,

\begin{equation}
\label{eq:cs2}
\cs^2 \;=\; \frac{d\ln\mu}{d\ln n},
\end{equation}
so stability and causality require $0\le\cs^2\le1$. Pressure and
energy density follow from $dp=n\,d\mu$ and $\varepsilon=\mu n-p$.
The nuclear matching state $(\mu_L,n_L,p_L)$ is the metamodel evaluated at
$n_L=2\nsat$; the pQCD matching state $(\mu_H,n_H,p_H)$ is fixed at
$\mu_H=2.6\,$GeV \cite{Gorda2021}. Every bridge joining them must satisfy

\begin{equation}
\label{eq:KKintegral}
p_H - p_L \;=\; \int_{\mu_L}^{\mu_H} n\, d\mu .
\end{equation}
The states consistent with both matching states occupy a three-dimensional
volume \cite{KomoltsevKurkela2022}. The GKKS generator samples a point
uniformly from this volume, splits the interval, and repeats the
construction within each subinterval \cite{GKKS2025bridge}. Recursion
adds successively finer structure while preserving the boundary conditions.

Our implementation \cite{PaperOneAdaptive} smooths the resulting curve
by diffusing $u\equiv\ln\mu$ in $x\equiv\ln n$,

\begin{equation}
\label{eq:heat}
\frac{\partial u}{\partial\tau} = D\,\frac{\partial^2 u}{\partial x^2},
\qquad D=\frac{c^2}{4},
\end{equation}
for unit time, holding $u$ fixed at both endpoints. The scale $c$ matches
the fractional density scale of GKKS ($\sigma/n=c$), but our diffusion
operator differs from theirs. In the continuum, $\cs^2=\partial u/\partial x$
obeys the same diffusion equation and remains within its initial range.
Fixing the endpoints preserves
$\int\cs^2dx=\ln(\mu_H/\mu_L)$; discrete boundary effects are examined in
Appendix~\ref{app:reinject}. Production draws sample $c$ uniformly on
$[0.2,0.4]$. The scans below fix the nuclear inputs and vary $c$ and the
recursion depth to separate smoothing effects from nuclear variation.

\begin{figure*}[t]
\includegraphics[width=\textwidth]{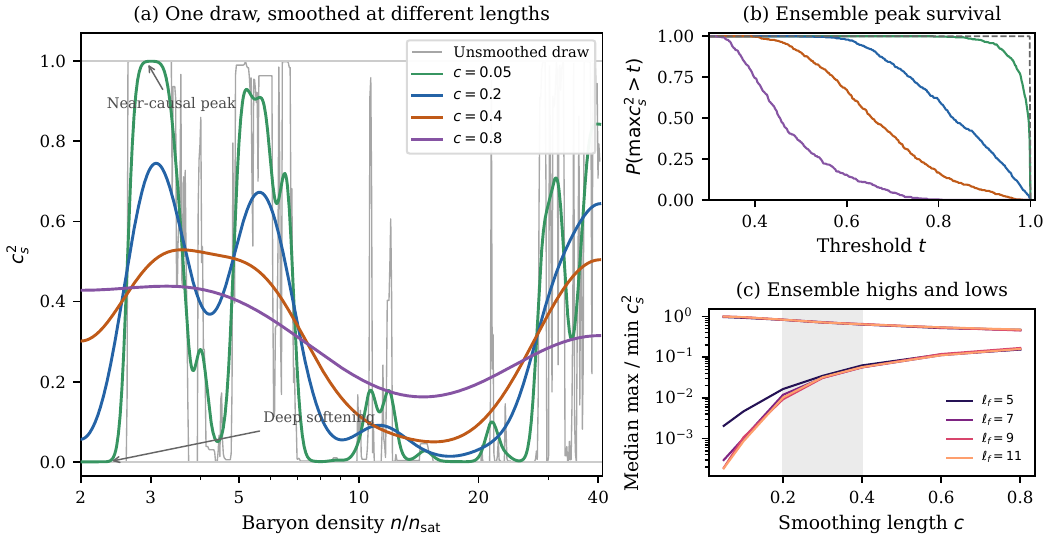}
\caption{\label{fig:edge_extremes}
\textbf{Smoothing suppresses stiff peaks and deep softening.}
(a)~One illustrative raw bridge (gray), smoothed at four lengths $c$.
All curves use the same raw draw and boundary conditions. Increasing $c$
lowers the stiff peaks and fills in the soft troughs.
(b)~Fraction of ensemble draws whose peak anywhere on the bridge
exceeds $t$, at recursion depth 9, before (dashed) and after smoothing
(colors as in a).
(c)~Median per-draw maximum (upper curves) and minimum (lower curves)
versus $c$, for four recursion depths; the production range is shaded.
Panel a uses fixed nuclear inputs and $X=2$; b and c use the
scan with fixed nuclear inputs with varied $X$.\llmfig}
\end{figure*}

GKKS derived the sound-speed correlations induced by diffusion. Their
smoothing scan showed a substantial change in the sound-speed curves
and comparatively little change in the mass--radius relation
\cite[Fig.~5]{GKKS2025bridge}.
Figure~\ref{fig:edge_extremes} shows how increasing $c$ lowers stiff peaks
and fills soft troughs, first for a single raw bridge and then across
ensembles. Some extremes survive in boundary cells
(Appendix~\ref{app:reinject}).

\subsection{A qualitative transition diagnostic}
\label{sec:peaks}

To assess how smoothing impacts our ability to identify phase
transitions, we introduce a simple qualitative diagnostic that can
retain discriminating power even when a transition is poorly resolved
or smoothed. We flag an EOS realization as potentially consistent with
an unresolved phase transition if a density interval satisfies all
three criteria:
\begin{enumerate}
\item $\cs^2$ decreases by a factor of at least two;
\item the energy per baryon $\varepsilon/n$ increases by at least
$10\,$MeV over that interval;
\item the interval ends no later than the largest central density
$n_\star$ reached on the ordinary stellar branch between
$1.1$ and $2.1\,\Msun$.
\end{enumerate}
For an EOS supporting a $2.1\,\Msun$ star on that branch, $n_\star$
is its central density at that mass. Otherwise we use the central
density at the branch's first mass maximum, provided the branch reaches
$1.1\,\Msun$. Later branches are excluded.

The criteria select a substantial softening, require a finite extent
in energy per baryon, and restrict it to matter accessible in massive
neutron stars. Changes in sound-speed structure motivate searches for
changes of composition \cite{gwastro-mergers-ns-AnnalaEvidenceQuarkMatter2020}. Radio measurements
establish the relevance of stars near two solar masses
\cite{Antoniadis2013,Fonseca2021}.   We adopt the two thresholds used in the first two criteria (factor of $2$ and a
scale of $10\,$MeV) as arbitrary indicators of significant changes: these diagnostics should correlate with phase
boundaries and substantial differences in underlying material properties without requiring detailed microphysical
calculations to derive whether these conditions occur.  

\begin{figure*}[t]
\includegraphics[width=\textwidth]{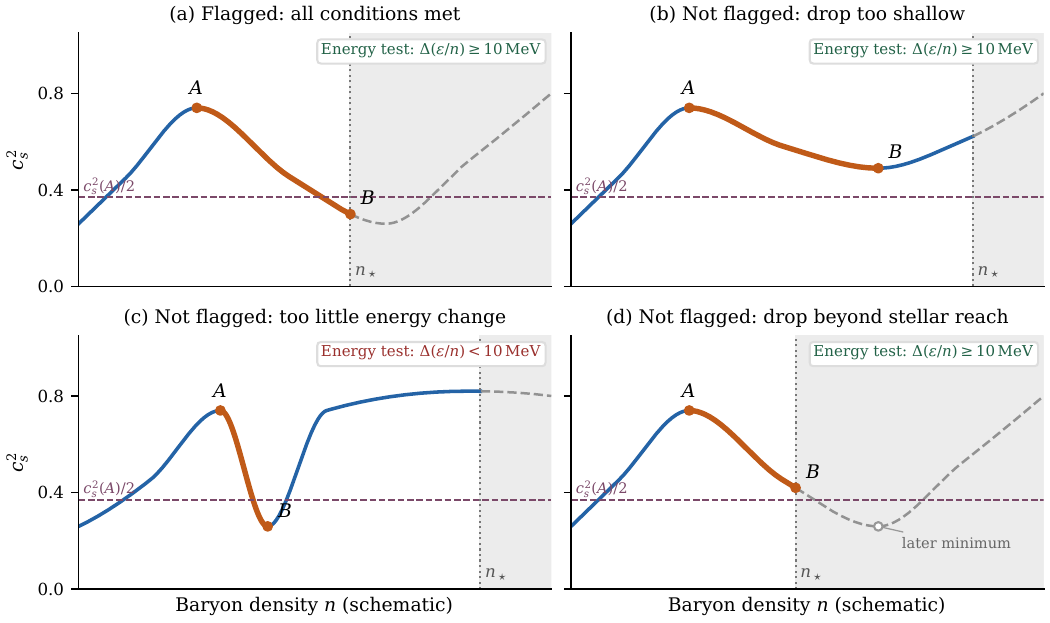}
\caption{\label{fig:feature_cartoon}
\textbf{Which sound-speed declines are flagged?} Schematic examples of
Eq.~\eqref{eq:feature_event}. The orange segment runs from the local peak
$A$ to the lowest point $B$ found before recovery or the stellar cutoff
$n_\star$. The dashed horizontal line is half the peak value; gray regions
are beyond the stellar density range. A decline is flagged only if it reaches
that line inside the star and the increase in $\varepsilon/n$ between
$A$ and $B$ is at least $10\,$MeV. That increase is evaluated from the
EOS and is reported in a separate box. In (a), the decline
already qualifies at the stellar cutoff, before reaching a trough. The analysis excludes
the first five bridge intervals next to the nuclear matching point.\llmfig}
\end{figure*}

Specifically, starting at a local peak $A$ in the bridge interior, we
select the lowest subsequent point $B$ before the curve recovers the
peak height or reaches $n_\star$. We require
\begin{equation}
\label{eq:feature_event}
\cs^2(B)\le\tfrac12\cs^2(A),\qquad
\left.\frac{\varepsilon}{n}\right|_B-
\left.\frac{\varepsilon}{n}\right|_A\ge10\,\mathrm{MeV}.
\end{equation}
The first five bridge intervals next to the nuclear matching point are excluded.
The endpoint $B$ may lie at the stellar cutoff before a trough is complete.
Figure~\ref{fig:feature_cartoon} shows a qualifying decline and examples
that fail the amplitude, energy-extent, or stellar-accessibility test.
Fig.~\ref{fig:feature_cartoon} illustrates our selection criteria.

\subsection{Effective dimension at a specified resolution}

\label{sec:metric}

The companion paper \cite{PaperOneAdaptive} defines effective dimension
by asking how many basis curves are needed to reproduce the EOS
profiles to a specified accuracy. For a specified relative error $\delta$, we use
\begin{equation}
d_{\rm eff}(\delta)=\min_{d=0,1,\ldots}\{d:\epsilon_d\le\delta\},
\label{eq:effective_dimension}
\end{equation}
where $\epsilon_d$ is the RMS reconstruction error relative to the
variation within the ensemble. We evaluate it on curves that were not
used to construct the modes. Here we apply the companion paper's curve
metric to the squared sound speed. Let $f_j$ and $g_j$ be the values
of $\cs^2$ for two EOSs at corresponding evaluation points. Their
squared distance is
\begin{equation}
D^2(f,g)=\sum_j q_j\frac{(f_j-g_j)^2}{s_f^2},\qquad
\sum_j q_j=1.
\label{eq:metric_cs2}
\end{equation}
The weights $q_j$ specify the density average, and $s_f$ sets the scale
of the sound-speed difference.

We use two evaluation grids, both logarithmically spaced: one over
$[\rho_{\rm sat},5\rho_{\rm sat}]$, and one over each EOS's bridge
interval $[n_L,n_H]$. Here $\rho=m_b n$ is the baryon mass density and
$\rho_{\rm sat}=2.7\times10^{14}\,\mathrm{g\,cm^{-3}}$.
The first grid compares curves at the same densities; their common
low-density EOS contributes no variation. The second compares curves
at the same fractional position in $\ln n$ between the two matching
points. Its physical density range therefore varies between EOSs.
The fixed-density calculation uses the paired $c=0.2$ and $0.4$
ensembles. The full-bridge calculation varies the pQCD scale $X$ at
fixed nuclear inputs, so it describes a different ensemble as well as
a different density interval.

We construct a mean curve $\bar f$ and orthogonal basis curves
(principal components) from one part of the ensemble. The basis curves
are ordered by the variation they explain. We then reconstruct the
remaining profiles using the first $d$ basis curves. Let $e$ label an
EOS in this separate test sample, $f_e$ its sampled $\cs^2$ profile, and
$\widehat f_e^{(d)}$ its reconstruction. The relative error is
\begin{equation}
\epsilon_d^2=\frac{\sum_e D^2(f_e,\widehat f_e^{(d)})}
{\sum_e D^2(f_e,\bar f)}.
\label{eq:metric_error}
\end{equation}
The denominator measures how much the test curves differ from the mean;
$\epsilon_d$ is the fraction of that RMS variation left unresolved.
For orientation, we use thresholds $\delta=50\%$, $5\%$, and $2\%$
(A, B, and C), corresponding approximately to current NICER information
and two optimistic third-generation GW observing scenarios.
Appendix~\ref{app:observational_resolution} gives the scale estimates and
their limitations. These are overall curve-accuracy benchmarks, rather
than numbers of modes measured by those observations. The normalization $s_f$
cancels from this ratio. Both smoothing settings use the same division
of raw draws into training and test samples. We repeat the calculation
with different divisions to check sensitivity to this choice.

A second measure asks how much prior probability lies close to a
reference curve $f_{\rm ref}$. Setting $s_f=1$, we assign each sampled
EOS $i$ a Gaussian weight
\begin{equation}
Q_i=D^2(f_i,f_{\rm ref}),\qquad
L_{\sigma,i}=\exp[-Q_i/(2\sigma^2)].
\label{eq:metric_resolution_weight}
\end{equation}
The width $\sigma$ sets the RMS difference scale in $\cs^2$.
The effective fraction of the prior selected by these weights is
$\eta=\langle L_\sigma\rangle^2/\langle L_\sigma^2\rangle$, where the
averages are over unweighted prior draws. Its logarithmic slope is
\begin{equation}
\begin{split}
d_{\rm ESS}(\sigma)&=\frac{d\ln\eta}{d\ln\sigma}\\
&=\frac{2}{\sigma^2}
\left[\langle Q\rangle_\sigma-
\langle Q\rangle_{\sigma/\sqrt2}\right],
\end{split}
\label{eq:metric_volume}
\end{equation}
where $\langle Q\rangle_\sigma=\sum_i Q_i L_{\sigma,i}/\sum_i L_{\sigma,i}$.
For a locally uniform $d$-dimensional distribution, away from its
boundaries, $\eta\propto\sigma^d$ at small $\sigma$, and the slope
approaches $d$. For an EOS prior, the slope can
change with the reference curve and accuracy; it need not equal the
number of reconstruction modes in Eq.~\eqref{eq:effective_dimension}.
We use the same reference curves under both priors and retain only
widths for which both weighted averages have adequate sample support.

\section{Results}
\label{sec:edges}
\label{sec:dimension}

We compare \result{FeaturePairs} pairs of EOS realizations, smoothing
each raw bridge at $c=0.2$ and $c=0.4$. Nuclear parameters are fixed
at the midpoints of Table~\ref{tab:model} and $X=2$.
We apply the same NICER/radio posterior-overlap score to both ensembles,
retaining the source-analysis priors. The companion paper
\cite{PaperOneAdaptive} describes the NICER information and source
approximations; Appendix~\ref{app:feature_test} specifies the selected
components, mass measure, and numerical checks used here. No pressure
correction is applied. We apply the criteria illustrated in
Fig.~\ref{fig:feature_cartoon} to each EOS before reweighting, so a change
in the flagged probability reflects both the altered curves and their
weights under the common score.

\begin{figure*}[t]
\includegraphics[width=\textwidth]{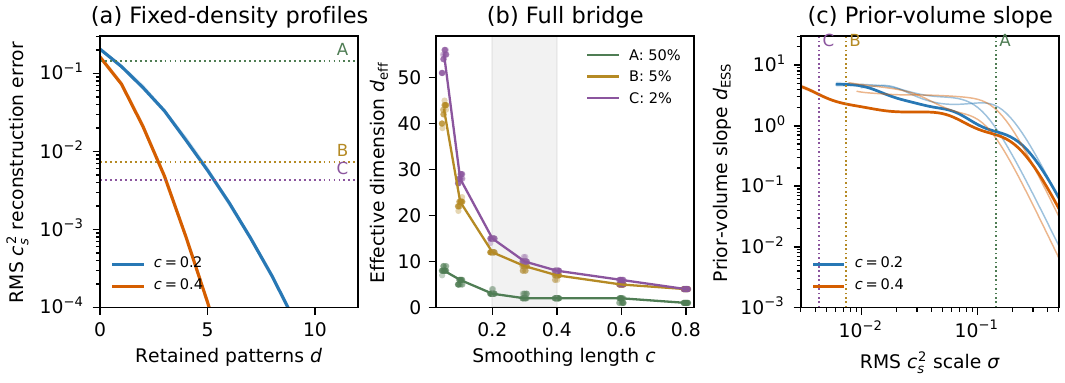}
\caption{\label{fig:resolution_metric}
\textbf{Reconstruction accuracy and prior-volume response.}
(a)~Absolute RMS reconstruction error in $\cs^2$ on separate test
samples from the paired ensembles over $1$--$5\rho_{\rm sat}$;
shading spans repeated choices of training and test samples.
Horizontal lines show the estimated absolute observing scales A--C.
(b)~Effective representation dimension versus smoothing length over the
full bridge at the rounded relative thresholds in
Table~\ref{tab:observational_resolution}. Points show repeated
choices of training and test samples at four recursion depths; lines
are their medians. The production range is shaded. The observing-scale
comparison applies to the physical density interval in (a); (b) uses
the same fractional tolerances over a different interval and ensemble.
(c)~The prior-volume slope, on a logarithmic vertical scale, for
Gaussian weights based on the sound-speed difference from three
reference EOSs used unchanged under both priors. Thick lines highlight
the common reference with the best sample support at B, with pointwise
$95\%$ Monte Carlo intervals; thin lines show the other two. Curves stop where weighting by
$L_\sigma$ or $L_\sigma^2$ leaves fewer than 100 effective draws
(Sec.~\ref{sec:metric}). The vertical markers show the RMS sound-speed
scales of scenarios A--C, estimated in
Appendix~\ref{app:observational_resolution}. The enlarged prior sample reaches B for the highlighted
reference under both priors; other curves stop where support fails.\llmfig}
\end{figure*}

Figure \ref{fig:resolution_metric} shows our results.
In the center panel, we see that increasing $c$ (horizontal axis) decreases the effective dimension (vertical axis)
needed to reach the relative error thresholds A, B, and C over the full bridge.
In the left panel, we demonstrate how the effective dimension is selected: at a given RMS error threshold (vertical axis),
we can determine how many sound-speed principal components (horizontal axis) are needed to reconstruct the paired
profiles to that accuracy.
On the right panel, we see another way to think about the effective dimension: versus the accuracy threshold as
parameter (on the horizontal axis).  For coarse measurement accuracy, the effective dimension is low; for sharp
measurements, it increases to O(few).  Smoothing eecreases the effective dimension, though as discussed in the
previous stud it is not large.

\begin{figure*}[t]
\includegraphics[width=\textwidth]{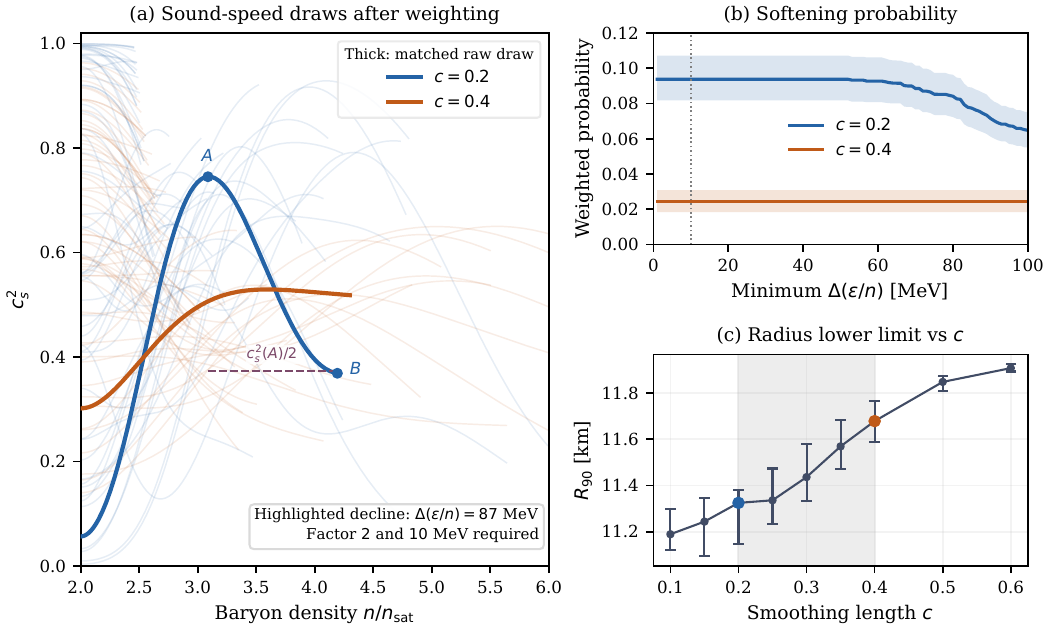}
\caption{\label{fig:feature_odds}
\textbf{Sound-speed morphology and the radius lower limit depend on smoothing.}
(a)~Sixty score-weighted draws at each of $c=0.2$ (blue) and $0.4$
(orange), truncated at their stellar-accessible density. Thick curves
show the same illustrative raw draw at both settings. Its blue decline
from $A$ to $B$ passes the factor-two and energy tests; the orange
curve does not. This pair was selected to illustrate loss of the event.
(b)~Weighted softening probability versus the required energy-per-baryon
increase, from the \result{FeaturePairs}-pair test. The dotted line
marks $10\,$MeV; shading gives pointwise $95\%$ paired-bootstrap
intervals. The primary probability difference has a $95\%$ interval
of about \result{FeatureDeltaLo}--\result{FeatureDeltaHi} percentage points.
(c)~$R_{90}$ versus $c$ for \result{RadiusScanPairs} common raw draws
at \result{RadiusScanSettings} settings, with $95\%$ paired-bootstrap
error bars. $R_{90}$ is the fifth percentile of $R(1.4\,\Msun)$,
the lower edge of its central $90\%$ interval. The production smoothing
range is shaded. All panels use fixed nuclear inputs, $X=2$, and the
same observational score (Appendix~\ref{app:feature_test}).\llmfig}
\end{figure*}

Figure \ref{fig:feature_odds} shows how smoothing changes meaningful science objectives.
The left panel illustates that smoothing erases strong  EOS variation, eliminating a priori selected configurations
which most indicate potential phase transitions.  The top right panel translates that qualitative observation into a
quantitative statement: the score-weighted probability that a draw satisfies the transition diagnostic described earlier.
At the $10\,$MeV threshold, the probability falls from \result{FeaturePostC02}\% at $c=0.2$ to
\result{FeaturePostC04}\% at $c=0.4$.
The bottom right panel shows that smoothing also changes the inferred NS radius:
increasing $c$ from $0.2$ to $0.4$ raises the fifth percentile of $R(1.4\,\Msun)$
(the lower edge of its central $90\%$ interval), denoted $R_{90}$, by about $\result{RadiusScanProductionShift}\,$km.

\section{Discussion and conclusions}
\label{sec:discuss}
\label{sec:conclude}

In this work, we demonstrate that the strong smoothing adopted by default in a Gaussian bridge construction can
strongly suppress signatures of phase transitions,  impact physical inferences about NS radii, and more broadly reduce
the effective dimension which observations can access about the underlying nuclear physics above and beyond the natural
smoothing produced by the TOV relation connecting the EOS to NS observables. 

Mroczek and collaborators \cite{Mroczek2023} showed that
current observations can accommodate sharp features in the sound speed.
Somasundaram, Tews, and Margueron \cite{Somasundaram2023Transitions}
found that EOSs with and without such structure can reproduce the
same stellar measurements. In practice, the outcome of a search for a
phase transition will depend upon potentially arbitrary choices about how
much prior weight these features receive at densities reached in neutron
stars, and on how the data change that weight.

In different EOS models, Brandes et al.\ found evidence against very low
average sound speeds in stellar cores \cite{Brandes2023Transitions}, and
Tang et al.\ found marginal support for an explicit first-order transition
\cite{Tang2025Transitions}.
Komoltsev found that the data could accommodate either a crossover or a
first-order transition \cite{Komoltsev2024Transitions}. Cao and Chen found
that the evidence for a strong first-order transition depends on the
treatment of pQCD, with the favored onset above the central density of
the most massive stable star in their default analysis \cite{CaoChen2026Transitions}.

In this work we restrict our focus to the stellar branch connected
to low-density stars, up to its first mass maximum. Strong softening
followed by sufficient stiffening can produce a second stable branch
\cite{Gerlach1968ThirdFamily,AlfordHanPrakash2013,Gorda2023StrongTransitions}.
Diffusion suppresses sharp structure in the EOS, and a sufficiently rapid
continuous change can still produce a second branch
\cite{Ayriyan2018MixedPhase,Blomqvist2026Twins}. An analysis that permits
both branches could look for stars with different radii or tidal
deformabilities at the same mass \cite{HanSteiner2019Transitions,Essick2023Transitions}.
Determining the stability and relative occupation of both branches lies
beyond the scope of this work.

\begin{acknowledgments}
The authors are grateful for computational resources provided by the LIGO
Laboratory and supported by National Science Foundation Grants PHY-0757058 and
PHY-0823459. This material is based upon work supported by NSF's LIGO
Laboratory which is a major facility fully funded by the National Science
Foundation.
ROS and ZZ also acknowledge assistance from Claude/Codex during the
implementation, operation, and drafting of the analyses in this manuscript;
Appendix~\ref{app:llm} describes that use.
\end{acknowledgments}

\appendix

\section{An alternative dimension diagnostic: covariance participation}
\label{app:participation}

\begin{figure}
\includegraphics[width=\columnwidth]{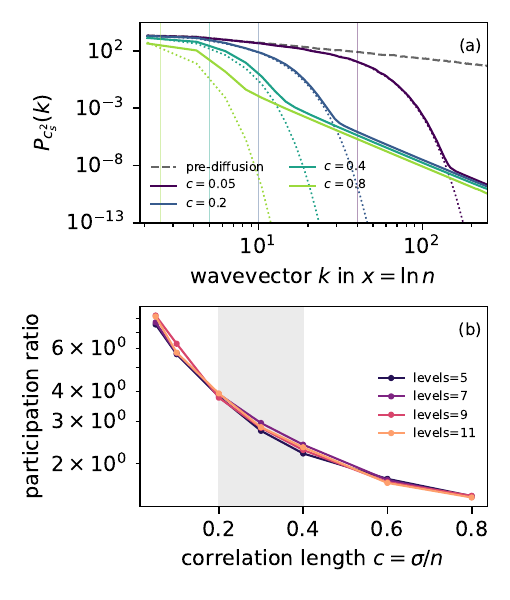}
\caption{\label{fig:spectrum}
\textbf{Diffusion suppresses short-wavelength variance.}
(a)~Power spectra of sound-speed variations along the bridge (recursion
depth 9): unsmoothed generator output (dashed), smoothed ensembles
(solid), and the parameter-free prediction obtained by multiplying the
generator spectrum by the squared diffusion filter of
Eq.~\eqref{eq:filter} (dotted; the small finite-step correction to the
continuum filter is included).  Vertical lines mark the filter scale
$k=2/c$.  The flat high-frequency tails bound unresolved small-scale power.
(b)~Participation ratio of the sound-speed profile covariance versus
smoothing length. Smaller values mean that variance is concentrated in
fewer linear modes; this does not measure a number of independent physical parameters.
The production range is shaded.\llmfig}
\end{figure}

Diffusion damps a sound-speed mode of wavenumber $k$ in $x=\ln n$ by
\begin{equation}
\label{eq:filter}
T(k)=e^{-Dk^2},\qquad D=\frac{c^2}{4}.
\end{equation}
The finite implicit steps reproduce this filter over the resolved
wavenumbers (Fig.~\ref{fig:spectrum}a).

Features narrower than roughly $c$ in $\ln n$ are strongly damped.
To summarize the remaining variance, we use the participation ratio of
the sound-speed covariance, with eigenvalues $\lambda_i$:
\begin{equation}
\label{eq:participation}
R_{\rm var}=\frac{(\sum_i\lambda_i)^2}{\sum_i\lambda_i^2}.
\end{equation}
At production smoothing lengths, a few modes dominate the variance
(Fig.~\ref{fig:spectrum}b). Accurate reconstruction also requires weaker
modes, which is why $R_{\rm var}$ is not interchangeable with the
accuracy-dependent dimension used in Sec.~\ref{sec:metric}.

\section{Boundary effects and pressure matching}
\label{app:reinject}

\label{sec:drift}
Holding $\ln\mu$ fixed at both endpoints preserves $\int\cs^2dx$ but
not the pressure integral in Eq.~\eqref{eq:KKintegral}. Our smoother
therefore leaves an $\mathcal{O}(1\%)$ QCD pressure mismatch at
production settings. GKKS identify a related defect in their
construction and judge it small compared with uncertainties in the matching conditions
\cite{GKKS2025bridge}. Here we examine how restoring pressure matching
selects the surviving curves.

\begin{figure*}
\includegraphics[width=\textwidth]{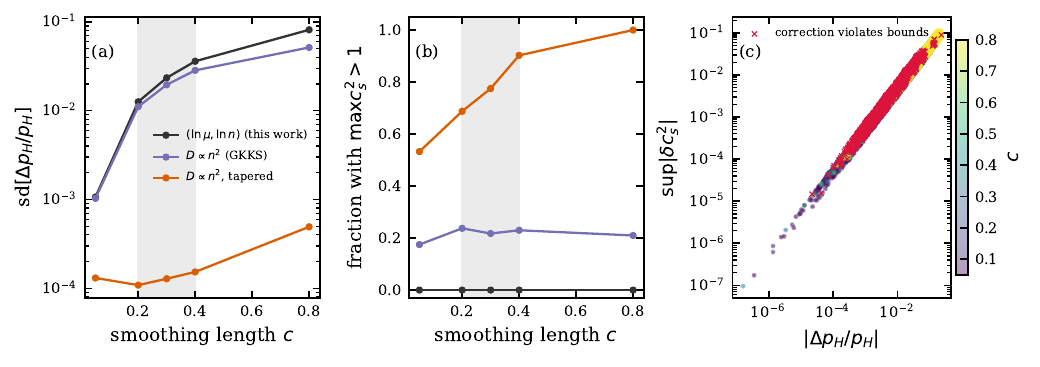}
\caption{\label{fig:scheme_tradeoff}
\textbf{Pressure matching and causality under changes to the smoothing and an interior correction.}
(a)~Spread in the QCD pressure error versus smoothing length for
our log-coordinate smoother, our implementation of the original GKKS
diffusion, and a version with diffusion reduced to zero near the endpoints.
The boundary profile used to reduce diffusion is our choice;
GKKS do not specify one. The production range is shaded.
(b)~Causality violations in the same ensembles. Restoring pressure
matching by changing the boundary treatment can create superluminal
segments; the log-coordinate smoother has no violations in these tests.
(c)~Sound-speed change required by the sine correction in
Eq.~\eqref{eq:reinject}, versus the pressure error removed. Color gives
$c$ for accepted curves; crosses mark corrections that leave the causal
range. This panel tests a different correction from the boundary taper
in (a,b).\llmfig}

\end{figure*}

Reducing diffusion to zero near the endpoints conserves $\int\mu\,dn$
and removes the pressure mismatch, but can produce superluminal sound
speeds (Fig.~\ref{fig:scheme_tradeoff}). The original GKKS equation is
causal in the continuum. Superluminal segments nevertheless occur in
our discretization and in the released smoother \cite{GKKSCodeRelease},
persisting under grid refinement and the release's spectral evolution;
the released pipeline removes them with a causality cut. Our
log-coordinate smoother remains causal in these tests.

The released-code tests use a fixed metamodel input and the extended
smoothing window, rather than the full published prior. We distinguish
pressure errors at the physical pQCD junction from those at the outer
window end.

An interior correction offers another route to pressure matching
[Eq.~\eqref{eq:reinject}]. It preferentially makes curves near the
causal limit acausal, so rejecting them further
reduces near-causal support. Removing large-pressure-error draws also
changes the maximum-mass distribution in our existing selection test.
That test does not calculate the stellar response to correcting an EOS.

The fixed endpoint values of $\ln\mu$ do not fix its slope. Near the
nuclear junction, the first few cells retain much of the generator's
sound-speed roughness. We exclude those cells from the transition flag
(Sec.~\ref{sec:construction}); this boundary behavior alone does not
establish the robustness of that exclusion. The supplement shows the
boundary profiles and the dependence of pressure error on smoothing,
recursion depth, and $X$.

We test the interior correction
\begin{equation}
\label{eq:reinject}
u(x)\;\to\;u(x)+\alpha\sin\!\bigl(\pi s(x)\bigr),\qquad
s=\frac{x-x_L}{x_H-x_L},
\end{equation}
choosing $\alpha$ so that $p(x_H;\alpha)=p_H$. The correction vanishes
at both endpoints and preserves $\int\cs^2dx$. Its sound-speed change is
$\delta\cs^2=\alpha\pi\cos(\pi s)/(x_H-x_L)$, bounded by
$|\alpha|\pi/(x_H-x_L)$. This change grows approximately linearly with
the pressure error removed. We accept a corrected curve only if
$0\le\cs^2\le1$; failures concentrate among curves that require larger
adjustments and start closer to the causal limit
(Fig.~\ref{fig:scheme_tradeoff}c).
This comparison is made at fixed $c$; the plotted crosses show failures
but do not by themselves establish the dependence on causal headroom.

\section{Weighting and numerical checks for the paired test}
\label{app:feature_test}

We use the companion paper's J0030, J0437, and J0614 mass--radius
scores and J0740, J0348, and J1614 radio-mass factors
\cite{PaperOneAdaptive}. Their product is $S$. Source descriptions and
approximations are given there. We omit the GW term and the J0740
mass--radius score, the latter to avoid counting its radio-mass
information twice.

Each mass--radius score integrates the released posterior density, or
its stated approximation, along the EOS curve with a fixed uniform
mass measure on $[0.4,2.1]\,\Msun$. Unsupported masses contribute zero;
the measure is not renormalized for each EOS. Since the source-analysis
priors are retained, $S$ measures posterior overlap rather than a
prior-independent likelihood.

For an event indicator $I_F$, the reported weighted probability is
\begin{equation}
\widehat P_c(F)=\frac{\sum_i S_i I_F(i)}{\sum_i S_i},\qquad
N_{\rm ESS}=\frac{(\sum_i S_i)^2}{\sum_i S_i^2}.
\end{equation}
We evaluate the same effective sample size within the event class
(Table~\ref{tab:feature_ess}). The intervals in
Fig.~\ref{fig:feature_odds} measure Monte Carlo uncertainty for this
specified score. The radius lower limit is the weighted fifth percentile
of $R(1.4\,\Msun)$ among draws supporting that mass; its error bars use
the same paired bootstrap. The radius scan uses
\result{RadiusScanPairs} common raw draws at \result{RadiusScanSettings}
values of $c$, reusing the original draws at $0.2$ and $0.4$ and adding
seven settings with the same branch rule and numerical tolerances.
On \result{RadiusScanRefinedPairs} draws per added setting, doubling
the stellar grid changes $R_{90}$ by less than
$\result{RadiusScanGridBound}\,$km. Source hashes and the aligned
radius/score arrays accompany the scan.

\begin{table}
\caption{\label{tab:feature_ess} Weight concentration in the
\result{FeaturePairs}-pair experiment, at the primary event threshold.}
\begin{ruledtabular}
\begin{tabular}{ccc}
$c$ & total $N_{\rm ESS}$ & event-class $N_{\rm ESS}$ \\
\hline
0.2 & \result{FeatureTotalEssC02} & \result{FeatureClassEssC02} \\
0.4 & \result{FeatureTotalEssC04} & \result{FeatureClassEssC04} \\
\end{tabular}
\end{ruledtabular}
\end{table}

The primary stellar sequences use 512 central-density points and local
refinement around the first resolved mass maximum. We retain the branch
connected to low-density stars, using a $0.002\,\Msun$ prominence
criterion to distinguish a maximum from numerical fluctuations. Later
increasing-mass segments are excluded. All \result{FeaturePairs} pairs
completed without a failed sequence or an unresolved first maximum.

On \result{FeatureRefinedPairs} pairs, doubling the central-density grid
changes the event probability by at most
\result{FeatureCentralGridPp} percentage points. Doubling the EOS grid
and diffusion steps changes it by less than
\result{FeatureEosGridPp} points. Changing the prominence criterion over
$5\times10^{-4}$--$10^{-2}\,\Msun$ changes or bounds the probability by
less than \result{FeatureProminenceBound}. Independent integrations
at the maxima agree within \result{FeatureReferenceTolerance} in
relative mass and radius. These changes are small compared with the
weighted contrast in Fig.~\ref{fig:feature_odds}, although individual
threshold-adjacent labels can differ. Configurations, source hashes,
and refinement results accompany the analysis.

\section{Observational scales for the reconstruction thresholds}
\label{app:observational_resolution}

The reconstruction error $\epsilon_d$ is relative to variation within
an EOS family. To relate it to an absolute sound-speed scale, define
\begin{equation}
S_f^2=\sum_j q_j\,\operatorname{Var}_{\rm prior}[\cs^2(\rho_j)],
\qquad a_d\simeq\epsilon_d S_f,
\label{eq:resolution_absolute}
\end{equation}
where the absolute RMS reconstruction error plotted in
Fig.~\ref{fig:resolution_metric}a is evaluated directly as
\begin{equation}
a_d^2=\frac{s_f^2}{N_{\rm test}}\sum_e
D^2(f_e,\widehat f_e^{(d)}).
\label{eq:absolute_reconstruction_error}
\end{equation}
The sum runs over the $N_{\rm test}$ test EOSs. The approximate
relation in Eq.~\eqref{eq:resolution_absolute} replaces the test sample's departure from the fitted mean by
the prior variance. On the fixed-density grid of Sec.~\ref{sec:metric},
$S_f$ is about $0.2$ for both paired ensembles. We compare this with
\begin{equation}
\sigma_{\rm obs}^2=\sum_j q_j\,
\operatorname{Var}_{\rm post}[\cs^2(\rho_j)],
\label{eq:resolution_observational}
\end{equation}
an average posterior variance over the same physical density interval.
A threshold of order $\sigma_{\rm obs}/S_f$ therefore places the
reconstruction error near the overall posterior spread. This scalar
comparison supplies an accuracy scale; it does not replace the full
observational covariance or determine which sound-speed patterns the
data resolve.

For current information, we reweight the companion paper's original
EOS tables with its NICER posterior-overlap score
\cite{PaperOneAdaptive}. On the common logarithmic density grid, the
remaining sound-speed spread is
$\sigma_{\rm obs}\simeq\result{ResolutionSigmaNICER}$.
This ensemble varies the nuclear inputs, whereas the paired
reconstruction tests fix them. The width is conditional on the adopted
EOS prior, with the source-analysis priors retained. It is neither a direct measurement
of sound speed nor a prior-independent NICER error bar. Adding the
cached radio-mass and GW factors changes the overall scale little.

For future observations, we use saved EOS samples from the
Zhu--O'Shaughnessy Fisher forecasts
\cite{gwastro-nsnuc-Fisher3g-Zhu2025,Zhu2026ThreeGPopulation}.
The two examples use a bimodal NS mass population and approximately
$25{,}000$ and $250{,}000$ detections with an ET--CE network.
For each sampled EOS, we evaluate
\begin{equation}
\cs^2(n)=\frac{dP/dn}{d\varepsilon/dn}
\label{eq:forecast_cs2_derivative}
\end{equation}
and interpolate onto the same density grid. Differentiating each
sample preserves the correlations between its pressure and energy
density. The resulting RMS spreads are approximately
$\result{ResolutionSigmaB2}$ and $\result{ResolutionSigmaB3}$.
Coarsening the density grid used for differentiation changes these
averages by less than $1\%$. These small widths are conditional on the
restricted, smooth relativistic mean-field EOS family, its parameter
priors, and the Fisher treatment of the waveform parameters. They
provide optimistic examples, not a forecast for a general
nonparametric sound-speed curve. The underlying Fisher analysis holds
non-EOS waveform parameters fixed when extracting their EOS information
\cite{Zhu2026ThreeGPopulation}.

\begin{table*}
\caption{\label{tab:observational_resolution}
Order-of-magnitude observing scales and rounded reconstruction
thresholds. The last two columns give the required basis sizes on the
paired fixed-density ensembles, unchanged across all five choices of
training and test samples. A includes nuclear-input variation; B and C
are restricted-RMF, conditional-Fisher examples with non-EOS waveform
parameters fixed. The correspondence is approximate:
$\delta S_f$ and $\sigma_{\rm obs}$ agree within a factor of two.}
\begin{ruledtabular}
\begin{tabular}{clcccc}
 & example & $\sigma_{\rm obs}$ in $\cs^2$ & $\delta$
 & $d_{\rm eff}$ ($c=0.2$) & $d_{\rm eff}$ ($c=0.4$) \\
\hline
A & current NICER score & $\result{ResolutionSigmaNICER}$ & $50\%$
 & \result{ResolutionModesAC02} & \result{ResolutionModesAC04} \\
B & 3G, $\sim25{,}000$ detections & $\result{ResolutionSigmaB2}$ & $5\%$
 & \result{ResolutionModesBC02} & \result{ResolutionModesBC04} \\
C & 3G, $\sim250{,}000$ detections & $\result{ResolutionSigmaB3}$ & $2\%$
 & \result{ResolutionModesCC02} & \result{ResolutionModesCC04} \\
\end{tabular}
\end{ruledtabular}
\end{table*}

\begin{figure}
\includegraphics[width=\columnwidth]{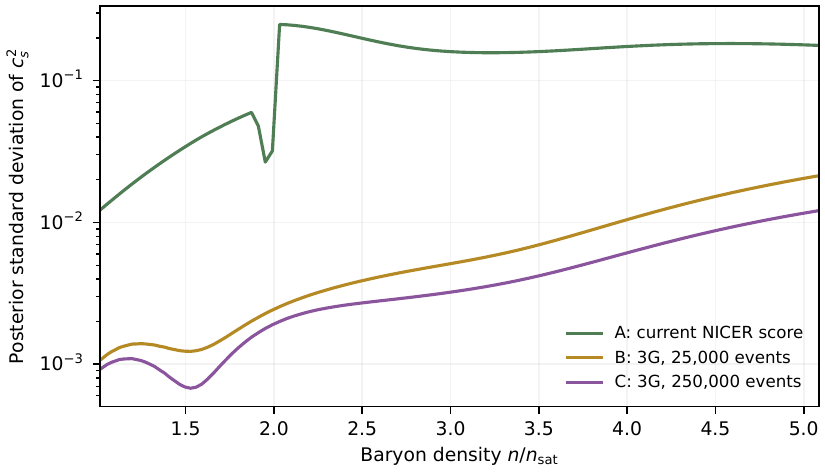}
\caption{\label{fig:observational_resolution}
Posterior standard deviation of $\cs^2$ on a common physical density
grid. A uses the companion paper's NICER-weighted ensemble; B and C
use the saved RMF Fisher samples. Their different EOS assumptions
contribute to the contrast in widths. The scalar RMS scales in
Table~\ref{tab:observational_resolution} average over the density
dependence shown here.\llmfig}
\end{figure}

We round the thresholds to $50\%$, $5\%$, and $2\%$ to represent these
three accuracy regimes (Table~\ref{tab:observational_resolution}).
The rounding avoids assigning precision to a comparison between
different EOS families. The same relative thresholds in the full-bridge
scan are descriptive tolerances only: that interval extends beyond the
stellar densities entering the scale comparison. At the more stringent
$1\%$ numerical benchmark, the paired ensembles need
\result{MetricDensityC02} and \result{MetricDensityC04} modes, and the
full-bridge ensembles at recursion depth 9 need
\result{MetricBridgeC02} and \result{MetricBridgeC04}. Those values
characterize representation accuracy, not a demonstrated observational
resolution. A measurement-based dimension would instead use the
likelihood's full sensitivity to the retained and omitted patterns,
as discussed in the companion paper \cite{PaperOneAdaptive}.
Forecasts for strong transitions illustrate why the measured masses and
their uncertainties matter for resolving the onset
\cite{ChatziioannouHan2020Transitions,LiEtAl2025Transitions}.

To extend Fig.~\ref{fig:resolution_metric}c to B, we generate five
million independent raw bridges with the same fixed nuclear inputs,
$X=2$, and recursion depth, and apply both smoothing choices to each.
Only sound-speed curves are evaluated. A compiled implementation of the
original generator and its diffusion operator reproduces the original
curves on identical random streams. We estimate the Monte Carlo error
from the joint influence function of the two weighted means in
Eq.~\eqref{eq:metric_volume}, retaining their covariance; bootstrap
checks and independent batches corroborate the errors. The highlighted
reference maximizes the smaller effective sample size across the two
priors at B. Both weightings exceed the required effective sample size
there, while the other reference curves stop wherever support fails.
The highlighted $c=0.2$ curve remains unresolved at C. These are direct
prior draws; adaptive sampling is not needed to reach B for this common
reference.

For comparison with stellar observables, we also apply the companion
paper's joint radius--tidal metric to $R(M)$ and $\ln\Lambda(M)$ over
$1$--$1.8\,\Msun$, scaling each by its ensemble RMS variation.
This test uses the \result{MetricStellarN} archived EOSs whose ordinary
stellar branch supports that full mass interval. It is a separate
calculation from the paired sound-speed test.

For the separate joint radius--tidal control, $1\%$ relative error
requires \result{MetricStellarMin}--\result{MetricStellarMax} patterns
for different choices of training and test samples. This range is unchanged on doubling the mass grid
or replacing linear interpolation with monotone cubic interpolation.
This result applies only to EOSs supporting the full mass interval.
The result becomes more sensitive to the choice of training curves and
interpolation at tighter accuracy thresholds.

\section{Use of large language models}
\label{app:llm}

We used large language model agents to implement and run analysis
and plotting code, prepare reports, and draft text. The authors
directed the work, revised the drafts, and selected the material.
The workflow included adversarial review and numerical cross-checks
\cite{whitepaper-transparent-agentic-science}. The authors take
responsibility for the paper's content.

\end{document}